\documentclass[pdflatex,sn-mathphys-num]{sn-jnl}

\usepackage{graphicx}%
\usepackage{amsmath,amssymb,amsfonts}%
\usepackage{amsthm}%
\usepackage[title]{appendix}%
\usepackage{xcolor}%
\usepackage{booktabs}%
\usepackage{bm}%
\usepackage{mathtools}%
\usepackage{array}%
\newcolumntype{L}[1]{>{\raggedright\arraybackslash}p{#1}}

\theoremstyle{thmstyleone}%

\newcommand{\Cov}{\operatorname{Cov}}

\newcommand{\E}{\mathbb{E}}
\newcommand{\diag}{\operatorname{diag}}

\begin{document}

\title[Binned likelihood for correlated MC events]{A binned likelihood for finite Monte Carlo simulations with correlated events}

\author*[1]{\fnm{Kozo} \sur{Fujisue}}\email{kfujisue@as.edu.tw}
\affil*[1]{\orgdiv{Institute of Physics}, \orgname{Academia Sinica},
\orgaddress{\city{Taipei}, \country{Taiwan}}}

\abstract{
To produce model predictions of complex observables in physics, 
Monte Carlo simulations are often employed. 
These simulations are frequently produced in several stages,
such as the generation of cosmic-ray induced air showers 
followed by the simulation of detector responses. 
In such cases, a single parent event can be used to generate 
multiple child events, leading to correlations between the child events. 
When the predictions are compared to real data,
the finite statistics of the simulated events, including such correlations,
must be taken into account.
In this study, we present a binned likelihood that
incorporates the statistical uncertainty of finite Monte Carlo simulations
with reused parent events. 
For practical use, likelihoods with different levels of approximation are introduced 
for both frequentist and Bayesian analyses. 
We demonstrate that the proposed likelihoods improve the
coverage compared with existing methods that ignore
these correlations.
}


\maketitle

\section{Introduction}\label{sec:intro}
A binned fit is a common method to 
compare observed data with model predictions.
In complex physical processes, such as extensive air shower development, 
Monte Carlo (MC) simulations are often used to produce model predictions of observables. 
Since we can only generate a finite number of simulated events,
the model predictions have statistical uncertainty to be taken into account. 
In many cases, a single parent event is used to generate multiple child events 
to reduce the computational cost of the simulation. 
One example is air shower experiments~\cite{PierreAuger:2021fkf,TelescopeArray:2014nxa,
IceCube:2019hmk,LHAASO:2025mlf,CTA-LSTProject:2023haa}. 
Simulating an air shower is expensive, 
so each simulated shower is thrown onto the detector many times with
different core positions, arrival directions, and detector states.
Similarly, the ReDecay fast simulation of LHCb~\cite{Muller:2018vny,LHCb:2023ssl} reuses one
simulated proton--proton collision and only re-simulates the decay of the signal particle.
Events made from the same parent are not independent, 
and ignoring this correlation makes the confidence or credible intervals too narrow. 

Several likelihoods account for the finite size of the
simulation~\cite{Barlow:1993dm,Conway:2011in,Bohm:2013gla,Chirkin:2013lya,
Glusenkamp:2017rlp,Glusenkamp:2019uir,Arguelles:2019izp,Dembinski:2022ios},
but they treat every simulated event as an independent draw.
The reuse of parents has been addressed for specific cases: 
the variance increase in a single bin
was derived for air showers~\cite{Supanitsky:2008zc}, and a bootstrap over the
parents was proposed for ReDecay~\cite{Muller:2018vny}.
Within a fit, CMS tied together the nuisance parameters of bins that share
simulated events~\cite{CMS:2022uul}, and a Gaussian MC covariance can be added
to the Poisson likelihood~\cite{Buckley:2018vdr}.
However, a binned likelihood that derives the MC uncertainty,
including the bin-to-bin correlations, from the reused parents
has not been formulated. 
In statistics, giving one weight to each independent group 
instead of each observation is the idea of the empirical likelihood~\cite{Owen:1988,Owen:1990,Owen:2001,
ZhongRao:2000,Berger:2020,Qin:2000} and of its Bayesian counterpart, the Bayesian
bootstrap~\cite{Rubin:1981}.

In this study, we formulate a binned likelihood for finite MC simulations
with reused parents based on this idea.
One weight is assigned to each parent, for example one simulated air shower,
and is shared by all bins, so the bin-to-bin correlations follow from the
simulation itself. 
We present the likelihood (Sec.~\ref{sec:parents}), approximations for maximum-likelihood
fits and MCMC sampling (Sec.~\ref{sec:map}), and a toy $X_\mathrm{max}$ template fit
showing that the derived likelihoods improve the coverage
over those that ignore the reuse (Sec.~\ref{sec:toy}).

\section{The likelihood of a finite simulation with correlated events}
\label{sec:parents}

\subsection{Parents and children}
\label{sec:hierMC}
\begin{figure}[t]
\centering
\includegraphics[width=\textwidth]{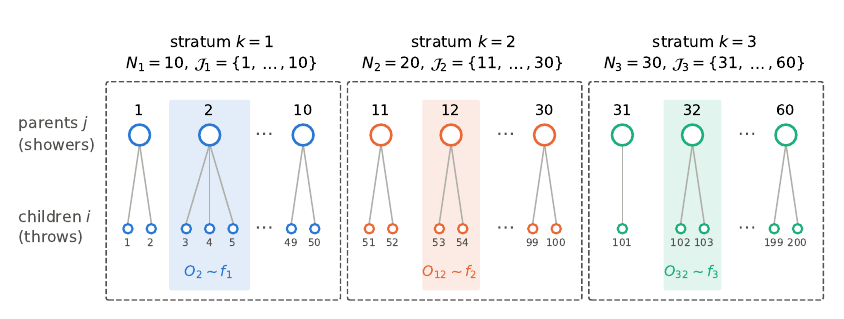}
\caption{An example of a two-stage Monte Carlo production with three strata. 
Parents $j$ and children $i$ are numbered
across the whole production. 
Shaded: the output $O_j$ of one parent, 
\textit{i.e.}, the parent together
with all its children, which is one draw from $f_k$.
In an air-shower simulation, the parents are showers, and the children are their throws onto the detector.}
\label{fig:schematic}
\end{figure}

We consider a simulation that is produced in two stages.
First, \emph{parents} are generated. 
Parents produced with the same settings, for example the same primary and energy interval,
form a group called a \emph{stratum} in survey sampling~\cite{Cochran:1977}.
Stratum $k$ is the set $\mathcal J_k$ of these parents, 
and its number of parents $N_k$ is fixed. 
Second, each parent $j$ is reused to generate a set $\mathcal I_j$ of
\emph{children} $i$. 
Parents and children are indexed across the whole production, so $j$
identifies its stratum, and $i$ identifies its parent (Fig.~\ref{fig:schematic}).

We call the quantities generated for parent $j$ and for all its children
the \emph{output} $O_j$ of the parent.
It contains both the true and the reconstructed quantities, 
since the true ones are needed to weight the events to a model 
and the reconstructed ones to select and bin them.
We require two properties of the outputs:
\begin{enumerate}
\item[(i)] the outputs of different parents are independent, and
\item[(ii)] within a stratum they are identically distributed: $O_j$ is
  drawn from one probability density $f_k(O)$.
\end{enumerate}
The density $f_k$ is the distribution that an infinite production of stratum $k$ would sample.
When every parent and its children are generated from fresh random numbers, 
(i) is satisfied, 
and since the parents of one stratum are generated by the same procedure, 
(ii) is satisfied by the definition of the strata.
In contrast, the children of one parent share its properties and are generally correlated.
The parent is therefore defined by independence, not by the stage of the simulation.
In a simulation with more than two stages, the parent is the unit
whose outputs are mutually independent,
its output comprises all quantities generated from it at the later stages, 
and the children are the events of the last stage. 

In an air-shower experiment with a surface detector array, 
for example, the parents are simulated showers, 
grouped into strata by primary mass and energy interval, 
or by any other difference in how they are generated.
Each shower is thrown many times onto a surface detector array
with different core positions, arrival directions and detector states.
Every throw, including those not triggered by the array, is a child.
The quantities of the shower, such as its energy and geometry, 
and those of all its throws,
such as the detected signals, form the output $O_j$. 
The outputs of different showers of the same stratum are 
independent and identically distributed, satisfying the requirements (i) and (ii).
The symbols used in this paper are summarized in Table~\ref{tab:symbols}, 
together with their counterparts in the toy study of Sec.~\ref{sec:toy}.

\begin{table}[t]
\caption{Symbols used in this paper and their counterparts in the $X_{\max}$ toy.}
\label{tab:symbols}
\centering\small
\begin{tabular}{@{}lL{0.41\textwidth}L{0.37\textwidth}@{}}
\toprule
symbol & meaning & $X_{\max}$ toy (Sec.~\ref{sec:toy})\\
\midrule
$k$, $N_k$ & stratum, its number of parents & primary (p, N, Fe), number of showers\\
$j\in\mathcal J_k$, $i\in\mathcal I_j$ & parent of stratum $k$, child of parent $j$ & shower, its reconstructions\\
$m$ & children per parent (Sec.~\ref{sec:toy}) & reconstructions per shower\\
$O_j$ & output of parent $j$ & true depth $X_j$ of a shower and its reconstructed depths $\{X^{\rm rec}_i\}_{i\in\mathcal I_j}$\\
$f_k$ & density of $O_j$ in stratum $k$ (infinite production) & joint density of $X_j$ and $\{X^{\rm rec}_i\}_{i\in\mathcal I_j}$ for primary $k$\\
$b$, $B$, $n_b$ & bin, number of bins, observed count & $X^{\rm rec}$ bin of 20\,g/cm$^2$\\
$\bm a$, $w_i$ & model parameters, weight of child $i$ & yields of the primaries, $a_k/(N_km)$\\
$\bm S_j$ & parent histogram (weighted histogram of the children of $j$) & histogram of one shower's reconstructions\\
$\hat{\bm\lambda}(\bm a)$ & MC prediction: weighted histogram of all children, $\sum_j\bm S_j$ & sum of the three templates scaled to the yields, $\sum_ka_k\hat{\bm t}_k$\\
$u_j$ & weight of parent $j$, a nuisance parameter & \\
$\hat K$, $\hat K^{0}$ & MC covariance of $\hat{\bm\lambda}$, from the parent histograms & \\
$\bm z$, $G$ & Gaussian nuisance parameters, $GG^\top=\hat K$ & \\
$L^{\rm p}$, $L^{\rm m}$ & likelihood with nuisances profiled, marginalized & \\
\bottomrule
\end{tabular}
\end{table}

\subsection{The prediction}
\label{sec:pred}
A binned analysis compares the observed counts $\bm n=(n_1,\dots,n_B)$ with the prediction
$\bm\lambda(\bm a)=(\lambda_1,\dots,\lambda_B)(\bm a)$ of a model with parameters $\bm a$, 
where $B$ is the number of bins. 
Each child $i$ has a weight $w_i(\bm a)$, which converts the simulated distribution 
into that of the model. 
The weight depends only on $\bm a$ and the output $O_j$ of its parent. 
The children of parent $j$ contribute to the bins through their weighted histogram,
\begin{equation}
  \bm S(O_j;\bm a)=\sum_{i\in\mathcal I_j}w_i(\bm a)\,\bm\iota_i,
  \label{eq:clustersum}
\end{equation}
where $\bm\iota_i$ is a selection vector: 
$\iota_{ib}=1$ if the child is selected in bin $b$ and $0$ otherwise. 
We call $\bm S_j=\bm S(O_j;\bm a)$ the \emph{parent histogram}. 
It is a fixed function of the output, 
and it is the total of a cluster, a group of correlated observations, in survey sampling. 

If we had infinite MC samples, 
every density of the output $f_k$ 
would be known, and the model prediction would be 
\begin{equation}
  \bm\lambda(\bm a;f)=\sum_kN_k\int\bm S(O;\bm a)\,f_k(O)\,\mathrm dO,
  \label{eq:lambdaF}
\end{equation}
where $f=(f_1,\dots,f_K)$.
In practice, the MC production is finite, 
so each term $N_k\int\cdots f_k(O)\,\mathrm dO$ is replaced 
by the sum over the
$N_k$ generated parents of the stratum,
\begin{equation}
  \hat{\bm\lambda}(\bm a)=\sum_k\sum_{j\in\mathcal J_k}\bm S_j
  =\sum_iw_i(\bm a)\,\bm\iota_i,
  \label{eq:lambdahat}
\end{equation}
which is the usual weighted histogram of the children.
By the requirement (ii), 
each $\bm S_j$ has the mean $\int\bm S(O;\bm a)f_k(O)\,\mathrm dO$, so
$\E[\hat{\bm\lambda}(\bm a)]=\bm\lambda(\bm a;f)$.
Since the children of one parent may contribute to different bins,
the components of $\hat{\bm\lambda}$ are generally correlated. 
The correlation is quantified in Sec.~\ref{sec:L1}. 

\subsection{The likelihood of the data and the simulation}
\label{sec:Lpar}
With an infinite MC production, the likelihood of the data would
be the Poisson likelihood with known $f$,
\begin{equation}
  L(\bm a)=\prod_{b=1}^B\mathrm{Pois}\bigl(n_b\,\big|\,\lambda_b(\bm a;f)\bigr).
  \label{eq:likelihood}
\end{equation}
With a finite production, the generated MC outputs are samples from the unknown $f$. 
By the requirements (i) and (ii), 
the outputs of stratum $k$ are independent draws from $f_k$, 
and their likelihood is $\prod_k\prod_{j\in\mathcal J_k}f_k(O_j)$. 
The observational and simulated data are independent, 
so the likelihood is a product of these factors, 
\begin{equation}
  L(\bm a,f)=\prod_{b=1}^B\mathrm{Pois}\bigl(n_b\,\big|\,\lambda_b(\bm a;f)\bigr)
  \prod_k\prod_{j\in\mathcal J_k}f_k(O_j).
  \label{eq:Lexact}
\end{equation}
As the production grows, the second factor confines $f$ to the true densities,
and Eq.~\eqref{eq:Lexact} reduces to Eq.~\eqref{eq:likelihood}.

The nuisance $f$ is infinite-dimensional.
If the generated outputs sufficiently cover the region relevant to the analysis,
$f_k$ can be approximated by a distribution on the generated outputs.
Following the nonparametric
likelihood~\cite{Owen:1988},
we approximate it by assigning a probability $u_j/N_k$ 
to the output $O_j$ of each parent $j$,
\begin{equation}
  f_k(O)=\sum_{j\in\mathcal J_k}\frac{u_j}{N_k}\,\delta(O-O_j),\qquad
  u_j\ge0,\quad \sum_{j\in\mathcal J_k}u_j=N_k.
  \label{eq:Fdiscrete}
\end{equation}
Setting $u_j=1$ for all parents corresponds to the MC production as generated. 
For general $\bm u$, the second factor of Eq.~\eqref{eq:Lexact} becomes the probability
of the generated outputs, $\prod_k\prod_{j\in\mathcal J_k}u_j/N_k$.
By inserting Eq.~\eqref{eq:Fdiscrete} into Eq.~\eqref{eq:lambdaF}, 
the prediction becomes a weighted sum over the parents,
\begin{equation}
  \bm\lambda(\bm a,\bm u)=\sum_k\sum_{j\in\mathcal J_k}u_j\,\bm S_j,
  \label{eq:lambda}
\end{equation}
and the likelihood is
\begin{equation}
  L_\mathrm{par}(\bm a,\bm u)=\prod_{b=1}^B\mathrm{Pois}\bigl(n_b\,\big|\,\lambda_b(\bm a,\bm u)\bigr)
  \prod_k\prod_{j\in\mathcal J_k}\frac{u_j}{N_k}.
  \label{eq:Lpar}
\end{equation}
The weight $u_j$ acts as a nuisance parameter assigned to every parent $j$. 
It coherently scales the contribution of all children generated from the same 
parent and represents the statistical uncertainty of the finite MC dataset including 
the correlations. 
The two factors of Eq.~\eqref{eq:Lpar} constrain the weights 
in different ways. 
The second factor is maximized at $\bm u=\bm 1$, 
where $\bm\lambda=\hat{\bm\lambda}$, 
while the first factor allows the weights to deviate 
from unity if the observed data prefer a different $\bm u$.  

The likelihood of Eq.~\eqref{eq:Lpar} is the same for frequentist and Bayesian analyses.
They differ only in how the nuisance parameters are removed.
A frequentist analysis maximizes the likelihood over them (profiling),
and a Bayesian analysis integrates it over them with a prior (marginalizing).
We write $L$ for a likelihood that still contains the nuisance parameters,
and $L^{\rm p}$ and $L^{\rm m}$ for its profile and marginal.

Profiling the weights of Eq.~\eqref{eq:Lpar} gives
\begin{equation}
  L_\mathrm{par}^{\rm p}(\bm a)=\max_{\bm u}L_\mathrm{par}(\bm a,\bm u),
  \label{eq:map_freq}
\end{equation}
which is Owen's empirical likelihood~\cite{Owen:1988,Owen:1990} 
in its stratified and clustered form~\cite{ZhongRao:2000,Berger:2020},
combined with a Poisson likelihood of the data as in Ref.~\cite{Qin:2000}.
Since the weights enter the data term only through the $B$ bins of $\bm\lambda$,
the maximization at fixed $\bm a$ reduces to solving $B+K$ equations,
one for each bin and one for each of the $K$ strata~\cite{Owen:1990,Owen:2001}.
Marginalizing the weights with a prior $p(\bm u)$ gives
\begin{equation}
  L_\mathrm{par}^{\rm m}(\bm a)=\int L_\mathrm{par}(\bm a,\bm u)\,p(\bm u)\,d{\bm u},
  \label{eq:map_bay}
\end{equation}
where the integral runs over the weights that satisfy $\sum_{j\in\mathcal J_k}u_j=N_k$ in every stratum.
We use the prior $p(\bm u)\propto\prod_ju_j^{-1}$~\cite{Ferguson:1973}.
The product of the simulation term $\prod_ju_j/N_k$ and $p(\bm u)$ is then flat,
\textit{i.e.}, $\bm u_k/N_k\sim\mathrm{Dir}(1,\dots,1)$,
which is the Bayesian bootstrap~\cite{Rubin:1981} over the parents.

\section{Approximations of the likelihood}
\label{sec:map}

Evaluating $L_\mathrm{par}$ can be costly for large MC datasets, 
since profiling requires sums over all parents at every step of the minimization,
and marginalizing requires sampling all $\sum_kN_k$ weights.
In the remainder of this section, 
we introduce approximations of the likelihood for practical use. 
The first is a Gaussian approximation of the MC fluctuation (Sec.~\ref{sec:L1}), which reduces 
the number of nuisance parameters. 
From this Gaussian approximation, two further approximations branch off 
independently of each other (Sec.~\ref{sec:closed}): 
one neglects the bin-to-bin correlation, 
and the other treats the observed counts as Gaussian. 
Table~\ref{tab:likelihoods} summarizes the likelihoods introduced in this section.

\subsection{Gaussian approximation}
\label{sec:L1}
Equation~\eqref{eq:Lpar} has one weight for each parent,
but the data term depends on them only through the deviation $\bm\lambda-\hat{\bm\lambda}$
of the prediction from the weighted histogram, which has only $B$ components.
If many parents contribute to each bin and none of them dominates,
this deviation is a sum of many small parent contributions,
and we approximate it by a multivariate Gaussian with zero mean and the covariance
\begin{equation}\label{prop:est}
  \hat K(\bm a)=\sum_k\frac{N_k}{N_k-1}\sum_{j\in\mathcal J_k}(\bm S_j-\bar{\bm S}_k)
  (\bm S_j-\bar{\bm S}_k)^\top,\qquad
  \bar{\bm S}_k=\frac1{N_k}\sum_{j\in\mathcal J_k}\bm S_j,
\end{equation}
the spread of the parent histograms within each stratum.
This is known as the cluster covariance~\cite{Cochran:1977,LiangZeger:1986}. 
By the requirements (i) and (ii), 
the parent histograms $\bm S_j$ of one stratum are independently and identically distributed. 
Therefore, $\hat K(\bm a)$ is an unbiased estimator of the MC statistical covariance of 
$\hat{\bm\lambda}$ at every fixed $\bm a$. 
The derivation from Eq.~\eqref{eq:Lpar} and the condition for the approximation are given in App.~\ref{app:gauss}.
Writing the deviation as $G\bm z$ with $GG^\top=\hat K$ and $\bm z\sim\mathcal N(\bm 0,I)$,
Eqs.~\eqref{eq:lambda} and \eqref{eq:Lpar} become
\begin{equation}
  \bm\lambda(\bm a,\bm z)=\hat{\bm\lambda}(\bm a)+G(\bm a)\,\bm z,
  \label{eq:lambdaz}
\end{equation}
\begin{equation}
  L_\mathrm{Gauss}(\bm a,\bm z)=\prod_{b=1}^B\mathrm{Pois}\bigl(n_b\,\big|\,\lambda_b(\bm a,\bm z)\bigr)\,
  \mathcal N(\bm z\,|\,\bm 0,I).
  \label{eq:L1}
\end{equation}
With the Gaussian approximation, 
the number of nuisance parameters is reduced from the number of parents $\sum_kN_k$
to the rank of $\hat K$, at most the number of bins $B$.
The approximation keeps only the first two moments of the parent histograms,
and it is not adequate when a few parents dominate a bin.

In a Bayesian analysis, the marginal likelihood 
$L_\mathrm{Gauss}^{\rm m}(\bm a)=\int L_\mathrm{Gauss}(\bm a,\bm z)\,d{\bm z}$ 
is computed by sampling $\bm z$ together with $\bm a$, for example by MCMC. 
In a frequentist analysis, profiling $\bm z$ has a unique maximum 
at $\bm z=G^\top\bm y$, where 
\begin{equation}
  \bm\lambda=\hat{\bm\lambda}+\hat K\bm y,\qquad y_b=\frac{n_b}{\lambda_b}-1.
  \label{eq:inner}
\end{equation}
This gives
\begin{equation}
  L_\mathrm{Gauss}^{\rm p}(\bm a)=\prod_{b=1}^B\mathrm{Pois}\bigl(n_b\,\big|\,\lambda_b\bigr)\,
  \exp\Bigl(-\tfrac12\,\bm y^\top\hat K\bm y\Bigr).
  \label{eq:Lprof}
\end{equation}
Equation~\eqref{eq:inner} is a system of $B$ coupled equations to be solved numerically, 
for example by Newton's method as done in the toy simulation study in Sec.~\ref{sec:toy}. 

\subsection{Per-bin and large-count limits}
\label{sec:closed}
Two further approximations of $L_\mathrm{Gauss}$ simplify the removal of $\bm z$.
They are alternatives, not successive steps: 
the per-bin approximation neglects the bin-to-bin correlation 
but keeps the Poisson term of the data,
and the large-count approximation replaces the Poisson term by a Gaussian 
but keeps the full $\hat K$.

\emph{Per-bin approximation.} The off-diagonal elements of $\hat K$ come from  
two contributions: bin-to-bin correlation when children of a parent 
enter multiple bins and the fixed number $N_k$ of parents,
which anti-correlates the bins of a stratum even if 
every set of children from one parent enters a single bin. 
The second contribution arises from subtracting the mean $\bar{\bm S}_k$ 
in Eq.~\eqref{prop:est}. 
If $\hat K$ is simply replaced by its diagonal, this anti-correlation is lost, 
and the variance of the difference between two bins is underestimated. 
We therefore use the uncentered second moments, without the subtraction, 
\begin{equation}
  \hat K^{0}(\bm a)=\sum_k\sum_{j\in\mathcal J_k}\bm S_j\bm S_j^\top,
  \label{eq:Ku}
\end{equation}
which contains only the first contribution 
and corresponds to treating the number of parents as Poisson distributed instead of fixed. 
With this approximation, $\hat K\to\diag\hat K^{0}$, 
the coupled equations (Eq.~\eqref{eq:inner}) become $B$ uncoupled equations, 
$\lambda_b=\hat\lambda_b+\hat K^{0}_{bb}y_b$.
The positive root of each equation is 
\begin{equation}
  \lambda_b^*=\tfrac12\Bigl[\hat\lambda_b-\hat K^{0}_{bb}
  +\sqrt{(\hat\lambda_b-\hat K^{0}_{bb})^2+4\hat K^{0}_{bb}n_b}\,\Bigr], 
\end{equation}
and it gives
\begin{equation}
  L_\mathrm{diag}^{\rm p}(\bm a)=\prod_{b=1}^B\biggl\{\mathrm{Pois}\bigl(n_b\,\big|\,\lambda_b^*\bigr)\,
  \exp\Bigl[-\frac{(\lambda_b^*-\hat\lambda_b)^2}{2\hat K^{0}_{bb}}\Bigr]\biggr\}.
  \label{eq:Ldiag}
\end{equation}
When every parent has one child, $\hat K^{0}_{bb}$ is equal to $\sum_iw_i^2\iota_{ib}$, 
and Eq.~\eqref{eq:Ldiag} becomes Conway's likelihood~\cite{Conway:2011in}.
When parents are reused, $\hat K^{0}_{bb} > \sum_iw_i^2\iota_{ib}$ 
because the children of one parent that enter the same bin fluctuate together.
Equation~\eqref{eq:Ldiag} therefore includes the increase of the MC variance in each bin due to the reuse,
but neglects the correlation between bins.
In a Bayesian analysis, the marginal likelihood with the same approximation is
\begin{equation}
  L_\mathrm{diag}^{\rm m}(\bm a)=\prod_{b=1}^B\int
  \mathrm{Pois}\Bigl(n_b\,\Big|\,\hat\lambda_b+\sqrt{\hat K^{0}_{bb}}\,z_b\Bigr)\,
  \mathcal N(z_b\,|\,0,1)\,dz_b,
  \label{eq:Ldiagm}
\end{equation}
and $\bm z$ is sampled together with the model parameters $\bm a$.
If the Gaussian distribution of $\lambda_b$ is replaced by a gamma distribution with shape
$\hat\lambda_b^2/\hat K^{0}_{bb}+1$ and rate $\hat\lambda_b/\hat K^{0}_{bb}$, 
which peaks at $\hat\lambda_b$, 
the integral is analytic and gives the effective likelihood of Ref.~\cite{Arguelles:2019izp}
with its MC variance $\sum_iw_i^2\iota_{ib}$ replaced by $\hat K^{0}_{bb}$.

\emph{Large-count approximation.} If the observed counts of all bins are large, 
the Poisson term of Eq.~\eqref{eq:L1} can be replaced by a Gaussian with mean $\lambda_b$ and
variance $\hat\lambda_b$,
\begin{equation}
  L_\mathrm{GG}(\bm a,\bm z)=\mathcal N\bigl(\bm n\,\big|\,\hat{\bm\lambda}+G\bm z,\,D\bigr)\,
  \mathcal N(\bm z\,|\,\bm 0,I),\qquad D=\diag\hat{\bm\lambda}.
  \label{eq:LGGz}
\end{equation}
The variance is taken at $\hat{\bm\lambda}$ instead of $\bm\lambda$
so that $D$ does not depend on $\bm z$.
By marginalizing $\bm z$, the likelihood becomes a multivariate Gaussian whose
covariance is the sum of the data and MC covariances,
\begin{equation}
  L_\mathrm{GG}^{\rm m}(\bm a)=\mathcal N\bigl(\bm n\,\big|\,\hat{\bm\lambda},\,D+\hat K\bigr).
  \label{eq:LGG}
\end{equation}
In the form usually minimized in a fit, it is written as
\begin{equation}
  -2\ln L_\mathrm{GG}^{\rm m}(\bm a)=\underbrace{(\bm n-\hat{\bm\lambda})^\top(D+\hat K)^{-1}(\bm n-\hat{\bm\lambda})}_{\chi^2(\bm a)}
  +\ln\det(D+\hat K)+\mathrm{const}.
  \label{eq:chi2_ln}
\end{equation}
The first term is the familiar $\chi^2=\sum_b(n_b-\hat\lambda_b)^2/\sigma_b^2$,
with the data and MC variances added in $\sigma_b^2$,
except that the full covariance $\hat K$ is used as the MC variance.
The second term appears because the covariance depends on $\bm a$ through
$\hat{\bm\lambda}$ and $\hat K$.
Profiling $\bm z$ instead of marginalizing it gives 
\begin{equation}
  -2\ln L_\mathrm{GG}^{\rm p}(\bm a)=\chi^2(\bm a)+\sum_b\ln\hat\lambda_b+\mathrm{const},
  \label{eq:LGGp}
\end{equation}
whose second term is $\ln\det D$ instead of $\ln\det(D+\hat K)$.
The difference, $\ln\det(I+D^{-1}\hat K)$, comes from the integral over $\bm z$ 
and is small when the MC variance is small compared to that of the data. 

\begin{table}[t]
\caption{The likelihoods introduced in Sec.~\ref{sec:map}, 
by the term of the simulation (rows) and the removal of its nuisance parameters (columns)
with the equation and what the removal requires. 
With one child per parent,
$L_\mathrm{diag}^{\rm p}$ is that of Conway~\cite{Conway:2011in}.
$L_\mathrm{GG}^{\rm m}$ is the $\chi^2$ with the MC covariance added to that of the data.}
\label{tab:likelihoods}
\centering\small
\renewcommand{\arraystretch}{1.35}
\begin{tabular}{@{}lllll@{}}
\hline
term of the simulation & \multicolumn{2}{l}{profiled ($L^{\rm p}$)} & \multicolumn{2}{l}{marginalized ($L^{\rm m}$)}\\
\hline
weights $\bm u$ & $L_\mathrm{par}^{\rm p}$, \eqref{eq:map_freq} & $B+K$ equations & $L_\mathrm{par}^{\rm m}$, \eqref{eq:map_bay} & sample $\bm u$\\
Gaussian, $\hat K$ & $L_\mathrm{Gauss}^{\rm p}$, \eqref{eq:Lprof} & $B$ equations & $L_\mathrm{Gauss}^{\rm m}$, \eqref{eq:L1} & sample $\bm z$\\
Gaussian, $\diag\hat K^{0}$ & $L_\mathrm{diag}^{\rm p}$, \eqref{eq:Ldiag} & closed & $L_\mathrm{diag}^{\rm m}$, \eqref{eq:Ldiagm} & sample $\bm z$\\
Gaussian, $\hat K$; Gaussian data & $L_\mathrm{GG}^{\rm p}$, \eqref{eq:LGGp} & closed & $L_\mathrm{GG}^{\rm m}$, \eqref{eq:LGG} & closed\\
\hline
\end{tabular}
\end{table}

\section{An example: \texorpdfstring{$X_{\rm max}$}{Xmax} template fit}
\label{sec:toy}
To demonstrate the likelihoods and to test the validity of the approximations, 
we perform a toy experiment measuring the depth of shower maximum $X_{\max}$ 
and fitting its binned distribution with templates generated with 
an MC simulation that reuses showers.

\subsection{Set-up of the toy experiment}
\label{sec:toy:setup}
\begin{figure}[t]
\centering
\includegraphics[width=\textwidth]{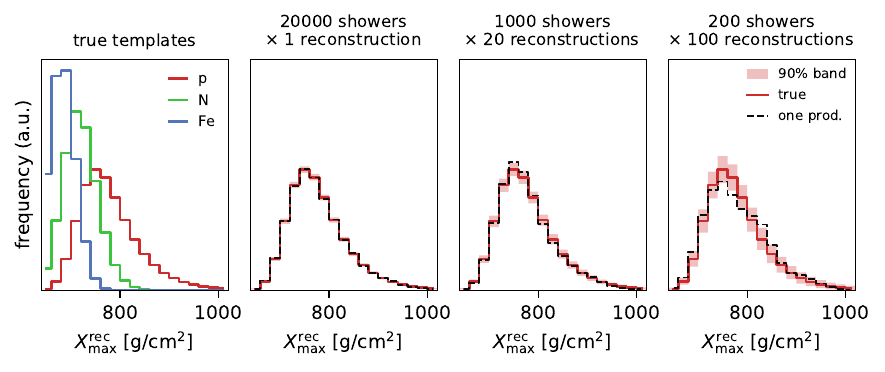}
\caption{Templates of the $X_{\max}$ toy for the $\sigma=20$\,g/cm$^2$ response. 
Left: the true templates of the three primaries. Right: proton
templates from productions of $N_km=2\times10^4$ simulated events, 
divided into $N_k$ showers reconstructed $m$ times: 
the central 90\% of 2000 productions (band), the true template
 (solid) and one of the 2000 productions (dashed).} 
\label{fig:xmaxtemplates}
\end{figure}

The toy air-shower experiment observes $X_{\max}$ and measures the composition 
of three components, proton, nitrogen, and iron, by fitting the observed binned counts 
with the templates of the three primaries. 
In the MC simulation of the templates, 
each primary is a stratum $k$, a parent is one air shower, 
and a child is one reconstructed event of the parent shower. 
The true depth $X_j$ of the parent $j$ of primary $k$ is independently 
drawn from a fixed distribution $g_k(X)$, taken from the
EPOS-LHC parametrization of Ref.~\cite{DeDomenico:2013wwa} at $\log_{10}(E/{\rm eV})=18.5$. 
For each simulated parent, the detector simulation is performed $m$ times,
and the reconstructed depth is drawn as $X^{\rm rec}_i=X_j+\sigma\,\varepsilon_i$ with $\varepsilon_i\sim\mathcal N(0,1)$
in each of the simulated child events $i$,
where $\sigma$ is the resolution of the toy experiment.
The simulated $X^{\rm rec}_i$ is histogrammed into 
bins from 640 to 1020\,g/cm$^2$ with a bin width of 20\,g/cm$^2$ for each primary 
to construct the templates. 
Figure~\ref{fig:xmaxtemplates} shows the true templates of the three primaries, 
\textit{i.e.}, the limit of an infinite MC production, together with 
proton templates constructed from finite MC samples.
All productions in the figure have the same number of children, $N_km=2\times10^4$,
but the variance of the templates depends on the ratio of
children to parents, illustrating how the reuse of parents inflates the MC statistical uncertainty.

The observed data are generated in the same way as the production, 
but with one reconstruction per shower,
with equal true fractions and a Poisson number of events of mean
$n_{\rm data}=500$ or 5000. 
The MC production has $N_km=2\times10^4$ reconstructions per
primary, $6\times10^4$ in total, which is 120 or 12 times the data.
Those of each primary are divided into $N_k=2\times10^4$, 5000, 1000 or 200 showers
reconstructed $m=1$, 4, 20 or 100 times. 
The resolutions $\sigma=5$, 20 and 60\,g/cm$^2$ are separately tested.
For each of the resulting 24 configurations, both the MC production 
and the observation are regenerated 400 times.

\begin{figure}[t]
\centering
\includegraphics[width=\textwidth]{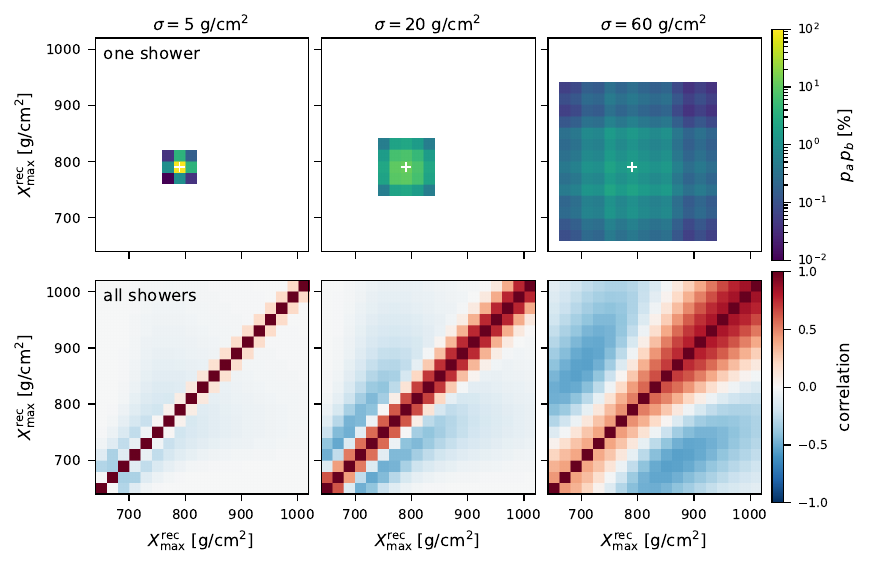}
\caption{Bin-to-bin correlation from the reuse of showers in the $X_{\max}$ toy 
with $m=100$ reconstructions per shower, for the three resolutions. 
Top: one proton shower at $X_{\max}=790$\,g/cm$^2$ (white cross). 
The product $p_ap_b$ of the fractions $p_a$ and $p_b$ of its 100 reconstructions in bins $a$ and $b$, 
\textit{i.e.}, the probability that two of them picked at random fall in $a$ and $b$, is indicated with colors. 
Bottom: correlation matrix of the MC prediction for all showers, 
computed from the true distributions for $N_k=200$ showers per primary 
($N_km=2\times10^4$ reconstructions) and equal fractions.}
\label{fig:xmaxcorr}
\end{figure}

Figure~\ref{fig:xmaxcorr} shows how the reuse correlates the bins for $m=100$.
The 100 reconstructions of one shower fall within a few $\sigma$ 
of its true depth $X_j$ and fluctuate together, 
so the shower contributes to the covariance of these bins (top row). 
The contributions of all showers, whose depths $X_j$ 
are distributed as $g_k(X)$, add up to the MC covariance 
$\Cov(\hat{\bm\lambda})=\sum_kN_k\Cov(\bm S_j)$, $j\in\mathcal J_k$, 
whose correlation is shown in the bottom row.
For $\sigma=5$\,g/cm$^2$, a shower feeds one or two bins and the correlation stays
near the diagonal, as the resolution is narrow compared to the bin width (20\,g/cm$^2$).
For the broader responses, it extends over several bins.
The negative correlations, blue bins in Fig.~\ref{fig:xmaxcorr}, 
arise because the number of showers of each primary is fixed. 
Without reuse ($m=1$), only these negative correlations remain. 

\subsection{Fits and coverage}
\label{sec:toy:fit}
For every set of the MC production and observation, 
a template fit is performed to estimate the yields of the three primaries. 
The model parameters are the expected numbers 
$\bm a=(a_1,\, a_2,\, a_3)$ of events of each primary, including those outside the fitted range,
and we fit $\phi_k=\ln a_k$ for numerical stability.
Every child of stratum $k$ has the same weight $w_i=a_k/(N_km)$, 
so the prediction is a simple weighted sum of templates $\hat t_{kb}$, 
$\hat\lambda_b(\bm a)=\sum_ka_k\hat t_{kb}$ with $\hat t_{kb}=n^{\rm MC}_{kb}/(N_km)$,
where $n^{\rm MC}_{kb}$ is the number of reconstructions of primary $k$ in bin $b$.
For the same reason, the cluster covariance is $\hat K(\bm a)=\sum_ka_k^2\hat K^{(k)}$,
where $\hat K^{(k)}$ is the term of stratum $k$ in Eq.~\eqref{prop:est} evaluated with $a_k=1$. 
Bins that contain no reconstruction of any primary are excluded from the fit, 
since their prediction is zero for any $\bm a$.

We perform the template fits using the profiled likelihoods of Sec.~\ref{sec:map}
and, for comparison, two likelihoods that ignore 
the reuse of showers: 
\begin{itemize}
\item $L_\mathrm{par}^{\rm p}$: Eq.~\eqref{eq:map_freq}, 
  profiled over the weight $u_j$ of every shower;
\item $L_\mathrm{Gauss}^{\rm p}$: Eq.~\eqref{eq:Lprof} with the full $\hat K$, 
  Eq.~\eqref{eq:inner} solved by Newton's method;
\item $L_\mathrm{diag}^{\rm p}$: Eq.~\eqref{eq:Ldiag} with the diagonal of $\hat K^{0}$ (Eq.~\eqref{eq:Ku});
\item $L_\mathrm{GG}^{\rm p}$: Eq.~\eqref{eq:LGGp} with the full $\hat K$;
\item Conway~\cite{Conway:2011in}: Eq.~\eqref{eq:Ldiag} with $\hat K^{0}_{bb}$ computed 
  as if every child were its own parent, 
  $\sum_iw_i^2\iota_{ib}=\sum_ka_k^2n^{\rm MC}_{kb}/(N_km)^2$;
\item no MC uncertainty: Eq.~\eqref{eq:likelihood} with $\lambda_b=\hat\lambda_b$.
\end{itemize}

For every fit and every primary $k$, we compute
\begin{equation}
  q_k=-2\biggl[\ln L\bigl(\phi_k^{\rm true},\hat{\hat{\bm\phi}}_{-k}\bigr)-\ln L(\hat{\bm\phi})\biggr],
  \label{eq:tk}
\end{equation}
where $\phi_k^{\rm true}$ is the true model parameter of the primary $k$,
and $\hat{\hat{\bm\phi}}_{-k}$ are the other two parameters re-minimized at fixed
$\phi_k=\phi_k^{\rm true}$. 
By Wilks' theorem~\cite{Wilks:1938dza}, $q_k$ asymptotically follows a $\chi^2$ distribution with one degree of freedom, 
so the truth is inside the 68\% profile-likelihood interval
when $q_k<1$, and the coverage is the fraction of experiments for which this holds. 
Since the production is redrawn in every experiment, 
the coverage measures the frequentist property of the interval 
under fluctuations of both the data and the simulation. 
A fit that neglects or underestimates the MC fluctuation covers less than 68\%.

\subsection{Results}
\label{sec:toy:results}

\begin{figure}[t]
\centering
\includegraphics[width=\textwidth]{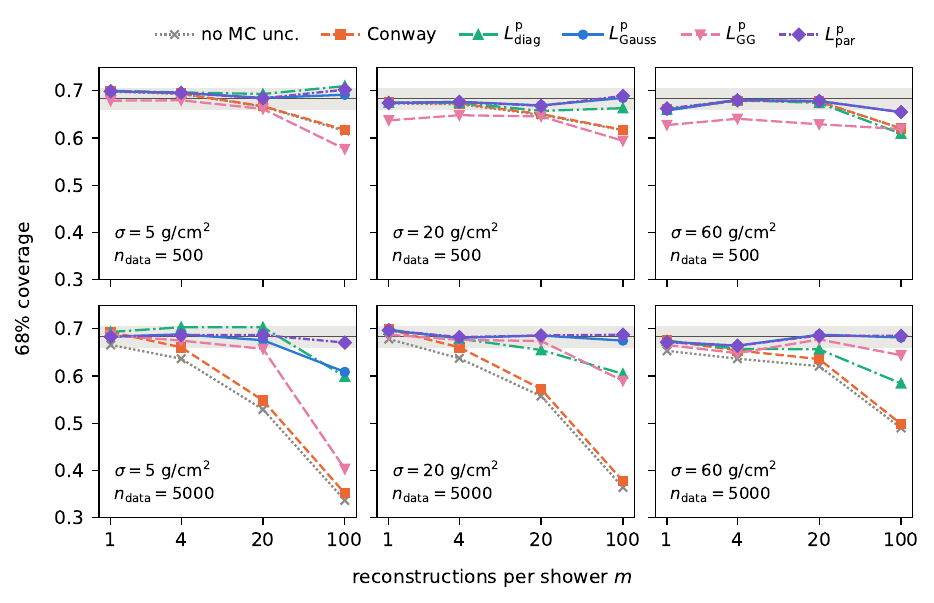}
\caption{Coverage of 68\% profile-likelihood intervals of $\phi_k$, 
pooled over the three primaries, 
versus the number $m$ of reconstructions per shower at a fixed number
$N_km=2\times10^4$ of reconstructions per primary. 
Columns: resolution of the
reconstruction. 
Rows: expected number of observed events. 
Grey bands show the statistical uncertainty of the evaluated coverage
with 400 experiments.}
\label{fig:xmaxgrid}
\end{figure}

Figure~\ref{fig:xmaxgrid} shows the coverage for the 24 configurations 
for different likelihoods. 
At $m=1$, with one child per parent, 
all fits that include the MC statistical uncertainty, 
except for $L_\mathrm{GG}^{\rm p}$, cover 68\% within the statistical uncertainty. 
At $n_{\rm data}=500$, the Gaussian approximation for the observed counts 
is not valid, so $L_\mathrm{GG}^{\rm p}$ under-covers. 
With a production at least 12 times larger than the data, 
the fit without MC uncertainty also covers.

At fixed $N_km$, $\sum_iw_i^2$ does not depend on $m$ 
and is small for this toy study, so Conway's
likelihood is close to the fit without MC uncertainty, 
and both under-cover more as $m$ and $n_{\rm data}$ grow. 
For $\sigma=5$\,g/cm$^2$, 
where a shower feeds one or two bins and the correlation stays near the diagonal 
(Fig.~\ref{fig:xmaxcorr}), $L_\mathrm{diag}^{\rm p}$ agrees with $L_\mathrm{Gauss}^{\rm p}$.
For the broader responses, it under-covers when the reuse is large,
as it neglects the spread of the children of a shower over several bins.

The empirical likelihood $L_\mathrm{par}^{\rm p}$ 
covers every configuration within or at the edge of the statistical uncertainty, 
and $L_\mathrm{Gauss}^{\rm p}$ also covers except for one configuration 
of $\sigma=5$\,g/cm$^2$, $n_{\rm data}=5000$, and $m=100$. 
Refitting the same replicas with $\Cov(\hat{\bm\lambda})$ analytically 
obtained from the truth instead of $\hat K$ restores the coverage, 
so the under-coverage is not due to the Gaussian approximation but to $\hat K$ itself.
Since $\hat K$ is estimated from the same showers as $\hat{\bm\lambda}$,
a template that fluctuates down also has a small variance and pulls the fit,
the same issue as in Neyman's $\chi^2$ with the observed counts as the variance~\cite{Baker:1983tu}. 
$L_\mathrm{GG}^{\rm p}$, which also uses $\hat K$, has the same issue 
and under-covers even at $n_{\rm data}=5000$ when 
each shower is reused $m=100$ times. 
$L_\mathrm{par}^{\rm p}$ is not affected, as it uses no estimated covariance.

In summary, when parents are reused and the MC fluctuation is not small 
compared with that of the data, the MC uncertainty should be evaluated 
from the parent histograms $\bm S_j$. 
This only requires keeping the identifier of the parent, 
\textit{e.g.}, the shower number, for every simulated event. 
We recommend $L_\mathrm{par}^{\rm p}$ when it is computationally feasible. 
In this toy study, its computational time was 
up to a few hundred times longer than that of $L_\mathrm{GG}^{\rm p}$. 
Otherwise, $L_\mathrm{Gauss}^{\rm p}$ with the full $\hat K$ is adequate 
unless few parents feed the bins where the MC fluctuation dominates. 
Two further simplifications are possible: 
$L_\mathrm{diag}^{\rm p}$, which neglects the bin-to-bin correlation, 
when each parent feeds only one or two bins, 
and $L_\mathrm{GG}^{\rm p}$, which has a closed form, 
when the observed counts are large and the MC fluctuation does not dominate. 
The validity and the cost of these approximations depend on the setup, 
and should be checked with realistic simulations for each analysis. 

\section{Conclusions}\label{sec:concl}
Binned fits are a common way to compare model predictions with observations.
In many physics experiments, 
the model prediction is made with a finite Monte Carlo simulation, 
in which parents may be reused to generate many children. 
The statistical uncertainty of MC including
the correlation induced by the reuse needs
to be incorporated; otherwise the confidence or credible intervals
may under-cover.

We have formulated a binned likelihood that incorporates the statistical uncertainty of 
a finite MC simulation with reused parents as a stratified empirical likelihood,
assigning one weight to each parent that is shared by all bins. 
For practical applications, we have derived approximations with fewer nuisance parameters, 
along with their profiled and marginalized likelihoods 
for frequentist and Bayesian analyses, respectively. 
When many parents contribute to each bin, the weights of the parents can be replaced 
by Gaussian nuisance parameters, at most one per bin, 
whose covariance is estimated from the parent histograms. 
This can be simplified further in two independent ways: 
by neglecting the bin-to-bin correlation, 
or by treating the observed counts as Gaussian when they are large. 
With a toy template fit, we have demonstrated 
that the profiled likelihoods improve the coverage compared with existing 
likelihoods that ignore the reuse of parents, 
and we have discussed the validity of the approximations. 
The proposed likelihoods can be applied to both frequentist and 
Bayesian analyses that use binned distributions, with the approximation 
chosen by balancing its accuracy against the computational cost for the analysis setup. 

\backmatter

\bmhead{Acknowledgements}
The author thanks Anatoli Fedynitch for reviewing the manuscript 
and for valuable comments.

\section*{Declarations}

\bmhead{Funding} The author acknowledges support from 
Academia Sinica grants AS-CDA-115-M01, 
and the National Science and Technology Council grant 113-2112-M-001-060-MY3. 
This work was supported in part by the Academia Sinica Grid Computing Center (AS-GCC) 
Grand Challenge Grant No. AS-GCS-113-M04. 

\bmhead{Conflict of interest} The author declares no competing interests.

\bmhead{Data Availability Statement} This manuscript has no associated data. 
[Author's comment: all results are obtained from the simulated toy study described in the text.]

\bmhead{Code Availability Statement} This manuscript has associated code/software in a data repository. 
[Author's comment: the likelihoods of this paper are implemented in the Python package \texttt{clmc}, 
available at \url{https://github.com/Kozo-Fujisue/clmc} and archived at Zenodo,
\url{https://doi.org/10.5281/zenodo.25826794}.]

\bmhead{AI Use Declaration} Claude Code (Anthropic; models Claude Opus 5.5, Opus 5.6 and Fable 5.2) was used to assist with code development, checks of the derivations, 
and drafting and language editing of the manuscript. 
The author reviewed and edited all output and takes full responsibility 
for the content of this article.

\begin{appendices}
\section{Gaussian approximation of the simulation}\label{app:gauss}
We derive Eq.~\eqref{eq:L1} from Eq.~\eqref{eq:Lpar} at a fixed $\bm a$,
first for profiling and then for marginalization.
The data term depends on the weights only through the $B$ components of the prediction.
For profiling, we therefore expand Eq.~\eqref{eq:Lpar} around $\bm u=\bm 1$,
separate the combinations of the weights that change the prediction from the others,
and maximize over the others.
We then give the condition under which the expansion holds.

\emph{Expansion.} We write $u_j=1+d_j$. The constraint $\sum_{j\in\mathcal J_k}u_j=N_k$ becomes
\begin{equation}
  \sum_{j\in\mathcal J_k}d_j=0
  \label{eq:dconstraint}
\end{equation}
for each stratum, and the prediction of Eq.~\eqref{eq:lambda} becomes
\begin{equation}
  \bm\lambda=\hat{\bm\lambda}+\bm\Delta,\qquad
  \bm\Delta=\sum_jd_j\,\bm S_j=\sum_jd_j\,\bm D_j,\qquad
  \bm D_j=\bm S_j-\bar{\bm S}_k\quad(j\in\mathcal J_k),
  \label{eq:lambdadelta}
\end{equation}
where the sums run over the parents of all strata,
and $\bar{\bm S}_k$ can be subtracted because of Eq.~\eqref{eq:dconstraint}.
In the simulation term, $\ln u_j=d_j-d_j^2/2+\mathcal O(d_j^3)$,
and the linear terms cancel by Eq.~\eqref{eq:dconstraint}.
Neglecting $\mathcal O(d_j^3)$, Eq.~\eqref{eq:Lpar} becomes, up to a constant,
\begin{equation}
  L_\mathrm{par}\simeq\prod_{b=1}^B\mathrm{Pois}\bigl(n_b\,\big|\,\hat\lambda_b+\Delta_b\bigr)\,
  \exp\Bigl(-\frac12\sum_jd_j^2\Bigr).
  \label{eq:Ld}
\end{equation}

\emph{Separation.} The data term depends on the $d_j$ only through the $B$ components of $\bm\Delta$.
We therefore divide each $d_j$ into a part fixed by $\bm\Delta$ and a remainder $r_j$,
\begin{equation}
  d_j=\bm D_j^\top\hat K^{-1}\bm\Delta+r_j,\qquad
  \hat K=\sum_j\bm D_j\bm D_j^\top,
  \label{eq:split}
\end{equation}
where this $\hat K$ is that of Eq.~\eqref{prop:est} apart from the factor $N_k/(N_k-1)\simeq1$.
Multiplying Eq.~\eqref{eq:split} by $\bm D_j$ and summing over $j$ gives
$\bm\Delta=\bm\Delta+\sum_jr_j\bm D_j$, so
\begin{equation}
  \sum_jr_j\,\bm D_j=\bm 0 .
  \label{eq:rconstraint}
\end{equation}
The $r_j$ thus do not change the prediction.
In $\sum_jd_j^2$, the cross term vanishes by Eq.~\eqref{eq:rconstraint}, and
\begin{equation}
  \sum_jd_j^2=\bm\Delta^\top\hat K^{-1}\bm\Delta+\sum_jr_j^2
  =\bm z^\top\bm z+\sum_jr_j^2,
  \label{eq:dsq}
\end{equation}
where $\bm\Delta=G\bm z$ with $GG^\top=\hat K$.

\emph{Profiling.} Inserting Eq.~\eqref{eq:dsq} into Eq.~\eqref{eq:Ld} gives
\begin{equation}
  L_\mathrm{par}\simeq\prod_{b=1}^B\mathrm{Pois}\bigl(n_b\,\big|\,\hat\lambda_b+(G\bm z)_b\bigr)\,
  \exp\Bigl(-\frac12\bm z^\top\bm z\Bigr)\,\exp\Bigl(-\frac12\sum_jr_j^2\Bigr).
  \label{eq:Lzr}
\end{equation}
The $r_j$ appear only in the last factor, which is maximized at $r_j=0$, where it is one.
The remaining factors are Eq.~\eqref{eq:L1}.

\emph{Marginalization.} With the prior of Sec.~\ref{sec:Lpar},
the weights of each stratum follow $\bm u_k/N_k\sim\mathrm{Dir}(1,\dots,1)$,
and the marginal likelihood is the average of the data term over this distribution.
The standard deviation of each $d_j$ is then close to one, so the expansion above does not apply.
However, the data term depends on the weights only through $\bm\Delta=\sum_jd_j\bm D_j$.
If many parents contribute to each bin and none of them dominates,
$\bm\Delta$ is a sum of many small contributions and is Gaussian by the central limit theorem.
Its mean is zero, and its covariance is
$\sum_k\frac{N_k}{N_k+1}\sum_{j\in\mathcal J_k}\bm D_j\bm D_j^\top\simeq\hat K$.
Averaging the data term over $\bm\Delta=G\bm z$ is the marginalization of $\bm z$ in Eq.~\eqref{eq:L1}.

\emph{Condition.} In the expansion used for profiling, the terms of $\mathcal O(d_j^3)$ are negligible if all $|d_j|$ are small.
To see when this holds, we consider a shift of bin $b$ by one standard deviation,
$\Delta_b=\sigma_b$ with $\sigma_b^2=\hat K_{bb}$.
The $d_j$ that give this shift with the smallest $\sum_jd_j^2$ are
\begin{equation}
  d_j=\frac{D_{jb}}{\sigma_b}=\frac{S_{jb}-\bar S_{kb}}{\sigma_b} .
  \label{eq:dshift}
\end{equation}
These satisfy $\sum_jd_j^2=1$,
so all $|d_j|$ are small only if many parents contribute to the bin and none of them dominates.
\end{appendices}


\end{document}